\pdfoutput=1
\documentclass[aps,pre,reprint, amsmath, amssymb,superscriptaddress,floatfix]{revtex4-1}

\usepackage{amsfonts} 
\usepackage{times,txfonts}
\usepackage{bm}
\usepackage{wasysym}
\usepackage{physics}
\usepackage{graphicx,tikz,placeins}
\usepackage{color}
\usepackage{soul}
\usepackage{comment}
\usepackage{nicefrac,xfrac}
\usepackage[retainorgcmds]{IEEEtrantools}
\usepackage[colorlinks=true,linkcolor=blue,urlcolor=blue,citecolor=blue,pdfusetitle]{hyperref}

\newcommand{\CEF}[1]{\textcolor{blue}{#1}}

\begin{document}
\title{
Interaction topology and heat-engine performance of driven Ising models with sublattice structure}

\author{Igor V. G. Oliveira}
\affiliation{Universidade de São Paulo,
Instituto de Física,
Rua do Matão, 1371, 05508-090
São Paulo, SP, Brazil}

\author{Fernando S. Filho}
\affiliation{Universidade de São Paulo,
Instituto de Física,
Rua do Matão, 1371, 05508-090
São Paulo, SP, Brazil}
\affiliation{UHasselt, Faculty of Sciences, Theory Lab, Agoralaan, 3590 Diepenbeek, Belgium}

\author{Bart Cleuren}
\affiliation{UHasselt, Faculty of Sciences, Theory Lab, Agoralaan, 3590 Diepenbeek, Belgium}

\author{Carlos E. Fiore}
\affiliation{Universidade de São Paulo,
Instituto de Física,
Rua do Matão, 1371, 05508-090
São Paulo, SP, Brazil}

\date{\today}

\begin{abstract}
Ising models with sublattice structure exhibit a rich variety of behaviors, ranging from conventional order--disorder transitions to geometrically frustrated phases. In this work, we study the Ising model on three sublattices of a triangular lattice, in contact with two thermal reservoirs and subjected to a non-conservative driving. Three interaction configurations are considered: ferromagnetic, ferrimagnetic, and frustrated. They are analyzed both in the all-to-all (mean-field) description and on the triangular lattice. In both descriptions, the exact mapping of the nonequilibrium steady state onto an equilibrium distribution allows heat, power and entropy production to be obtained as ensemble averages. Although all of them are described by relatively similar equations of state, their phase diagrams and thermodynamic properties are significantly different. While the ferromagnetic and ferrimagnetic cases exhibit a simpler phase diagram, the frustrated one presents distinct ordered phases, separated by continuous and discontinuous transitions in the all-to-all case and only continuous ones on the triangular lattice. Such differences are also reflected in the heat-engine performance: ferromagnetic interactions allow efficiencies reaching the Carnot bound and close to the Curzon--Ahlborn value at maximum power, whereas the efficiency is drastically reduced in the ferrimagnetic case, and our results suggest that no heat-engine regime exists for frustrated interactions. These findings reveal an interesting interplay between the topology of the sublattice interactions and the nonequilibrium thermodynamics.

\end{abstract}

\maketitle

\section{Introduction}
\label{sec-intro}

Over the past two decades, stochastic thermodynamics has provided a consistent description of small systems operating far from equilibrium, in which thermal fluctuations are comparable to the mean energy exchanges and play a central role \cite{seifert2012stochastic,tome2015stochastic}. In this framework, thermodynamic quantities such as work, heat, and entropy production are defined at the level of single stochastic trajectories, which allows nonequilibrium steady states (NESS) to be characterized in terms of probability currents  \cite{tome2006entropy,tome2015stochastic,oliveira2024entropy}. It also leads to fluctuation relations constraining the statistics of these quantities and to the determination of optimal finite-time protocols \cite{schmiedl2007stochastic}. Such concepts have been applied to 
 a vast context, ranging from condensed matter systems \cite{wu2002lectures,komura2012non} and open quantum systems \cite{schaller2014open,campbell2025roadmapquantumthermodynamics,franklin}, to chemical reaction networks \cite{schmiedl2007stochastic,tome2006entropy} and biological and ecological models \cite{Kussell2014,tome2025stochastic}. 
 
Among the main applications of stochastic thermodynamics is the analysis of nanoscale heat engines, both classical and quantum \cite{PhysRevE.107.044102,campisi2016power,molitor2020stroboscopic,forao2025statisticspowerefficiencycollisional,resonant}. In this context, collective effects have been considered as a mechanism to enhance performance, since interactions among the constituent units may give rise to cooperative behavior and Ising models constituting
ideal platforms \cite{yeomans1992statistical,salinas2001ising,Cipra01121987}.
In addition, Ising-like models coupled to two thermal baths \cite{mamede2025exact,mamedeepl} and subject to a non-conservative driving force \cite{vroylandt2017collective,mamede2023thermodynamics} exhibit other remarkable features, such as the splitting of phase transitions into different transition points~\cite{gustavo,fernando,bp6n-vlhb}. For suitable parameter choices, these systems can also operate in a heat-engine regime \cite{gustavo,fernando,bp6n-vlhb}. However, these studies are restricted to ferromagnetic couplings and, hence, to the usual order--disorder phase transition.

 Geometrical frustration arises whenever competing interactions cannot be
simultaneously minimized, so that no spin configuration satisfies all bonds at
once, giving rise to a macroscopically degenerate ground state
\cite{diep2013frustrated}. The antiferromagnetic triangular lattice is its
prototypical realization, and it remains an active subject in both classical and
quantum settings, as illustrated by the interplay between static holes and
frustrated spin backgrounds in two-dimensional quantum materials
\cite{van2022holes}, field-induced disordered ground states
\cite{bordelon2019field}, and localized fermions in nonequilibrium quantum
systems \cite{regeciova2024localized}. 
Nevertheless, the role of energetic frustration in systems driven
by non-conservative forces and coupled to multiple reservoirs remains largely
unexplored, particularly regarding their operation as heat engines. 

A natural question is then whether the  presence of an ordered phase suffices for a collective heat engine, or whether the topology of the interactions  (e.g. energetic frustration) plays a decisive role \cite{mamede2023thermodynamics}. In this paper, we conciliate these ideas by extending the interplay between non-conservative driving forces and two thermal baths to Ising models with sublattice structure, in which the relative signs of the couplings give rise to ferromagnetic, ferrimagnetic and frustrated configurations. 
We address a triangular lattice partitioned into three sublattices, A, B and C, whose spins interact either in an all-to-all fashion (mean-field description) or through nearest neighbors on the lattice. The couplings $J_{\alpha\beta}$ between sublattices favor either ferromagnetic ($J_{\alpha\beta}<0$) or antiferromagnetic ($J_{\alpha\beta}>0$) alignment, whereas the driving force $F$ and the temperature difference between the reservoirs set the nonequilibrium conditions.
While the ferromagnetic case has been addressed previously~\cite{mamede2025exact,mamedeepl}, and the ferrimagnetic one maps onto it with a staggered driving, the frustrated configuration has no counterpart in previous studies. As we show, frustration not only reshapes the phase diagram, giving rise to distinct ordered phases, but also prevents the suppression of dissipation by the ordering and precludes the heat-engine regime, revealing that the topology of the interactions, rather than the mere presence of an ordered phase, rules the thermodynamic performance.

This paper is organized as follows. In Sec.~II, we
introduce the model, the exact mapping of the NESS onto an equilibrium
distribution and the resulting expressions for the thermodynamic quantities.
Sec.~III presents the all-to-all description and thermodynamic expressions.
Phase diagrams, heat-engine performance and dissipation in the all-to-all
case are discussed in Sec.~IV, whereas Sec.~V is devoted to the triangular
lattice. Conclusions are drawn in Sec.~VI, and the lattice phase diagrams
of the ferrimagnetic and ferromagnetic cases are shown in Appendix~A.
\section{Model and Thermodynamics}
\label{model-thermodynamics}
We consider a system composed of $N$ interacting units $i \in \{1,2,\dots,N\}$ at a triangular lattice ($k=6$), each occupying one $s_i=\pm1$.
A microstate is specified by the configuration $s\equiv(s_1,\dots,s_i,\dots,s_N)$, which has the energy
\begin{equation}
E_s= \sum_{i=1}^N\sum_{\delta=1}^{k/2}J_{i,i+\delta}s_is_{i+\delta},
\label{General_Energy}
\end{equation}
where 
$J_{i,i+\delta}<0$ and $J_{i,i+\delta}>0$ couplings favor parallel and antiparallel alignment between sublattices \cite{diep2013frustrated,tamashiro1997bethe}, respectively. 
Analysis will be carried
 out for three cases:
 \begin{itemize}
\item Frustrated case ($J_{AB}=J_{BC}=J_{CA}=J>0$): for $\bar\beta J>(\bar\beta J)_c$, the ordered phases are $m_A\neq m_B\neq m_C$ (small $|F|$), $m_A=m_B>0>m_C$ ($F>0$) and $m_A>0>m_B=m_C$ ($F<0$), all of them threefold degenerate;
\item Ferrimagnetic {case} for $J_{AB}=J_{BC}=J>0$ and $J_{CA}=-J<0$
 as $\bar \beta J> (\bar\beta J)_c$. In such case, the ordered solutions satisfy $m_A=m_C\ne m_B$ and it is {twofold degenerate};
\item Ferromagnetic case ($J_{AB}=J_{BC}=J_{CA}=-J<0$): the ordered solutions satisfy $m_A=m_B=m_C=m$, with $m\gtrless0$ selected by the initial condition and the value of $F$.
 \end{itemize}

The system is simultaneously coupled to two thermal reservoirs $\nu \in \{1,2\}$ at inverse temperatures $\beta_1>\beta_2$, where $\nu=1$ ($\nu=2$) 
denotes the cold (hot) reservoir. The parameter $\nu$ represents different transition pathways between a pair of states. Our model also incorporates a driving force $F$ related to transition between states $s$ and $s'$ through  the quantity 
\begin{equation}
F^{(\nu)}_{s's}\equiv Fd^{(\nu)}_{s's},
\end{equation}
with $s'\equiv (s_1,\dots,-s_i,\dots,s_N)$. The increments $d^{(\nu)}_{s's}$ satisfy the antisymmetry relation $d^{(\nu)}_{s's} = -d^{(\nu)}_{s s'}$. We further assume that they depend on the reservoir according to $d^{(1)}_{s's} = -d^{(2)}_{s's}$, corresponding to opposite directions of the driving force for the two reservoirs.
We adopt
$d_{s's}^{(\nu)}=1 $ according to a local spin flip $-1(+1)\rightarrow +1(-1)$ is associated to the contact with the cold(hot) thermal bath and $-1$ otherwise. 

Transition rates $\omega^{(\nu)}_{s's}$ for a transition $s\rightarrow s'$, due to the flip of a single unit, are given by
\begin{eqnarray}
    \omega^{(\nu)}_{s's}&=&\Gamma\exp\left[-\frac{\beta_\nu}{2}Q^{(\nu)}_{s's}\right],
    \label{transition}
\end{eqnarray}
where  
\begin{equation}
Q^{(\nu)}_{s's}\equiv \Delta E_{s's}-F^{(\nu)}_{s's}
\label{heat1}
\end{equation}
is the heat absorbed from reservoir $\nu$ due to the transition $s\rightarrow s'$ and $\Delta E_{s's}=-2\sum_\delta J_{i,i+\delta}s_i s_{i+\delta}$ and $\Gamma$ sets the time scale of the transitions. From now on, we shall
adopt $\Gamma=1$.
Analysis will be carried out in terms of the effective inverse temperature $\bar{\beta} = (\beta_1 + \beta_2)/2$ and the temperature difference $\Delta\beta = \beta_1 - \beta_2$.

\begin{figure*}[!t]
    \centering
    \includegraphics[width=\textwidth]{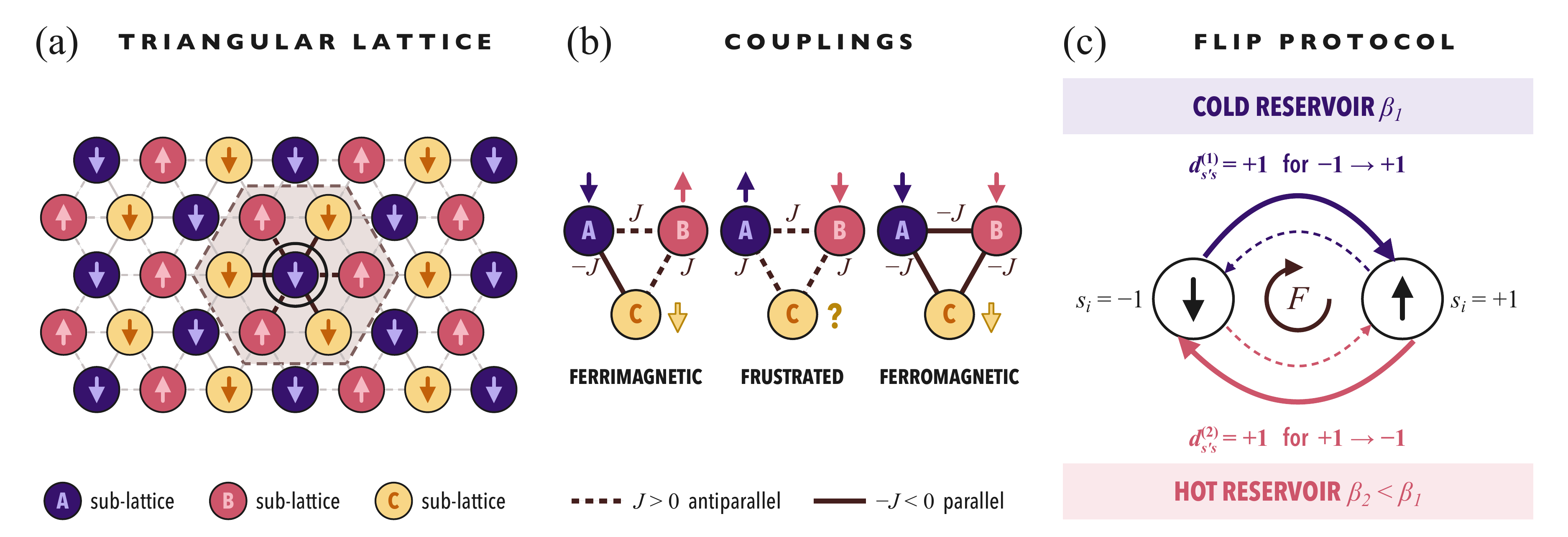}
    \caption{Schematics of the model. (a) Triangular lattice divided into the sub-lattices $A$ (navy), $B$ (red) and $C$ (yellow). Each site has $k=6$ nearest neighbors, all on the other two sub-lattices (shaded hexagon around the circled spin). The arrows show the ferrimagnetic ordered state $m_A=m_C<0<m_B$. (b) The three coupling configurations on an elementary triangle. Dashed bonds ($J>0$) favor antiparallel spins and solid bonds ($-J<0$) favor parallel spins. The arrows next to each site show a minimum-energy configuration; in the frustrated configuration the third spin cannot satisfy both of its bonds (question mark). (c) Flip protocol of a single spin. Each flip occurs through the cold ($\nu=1$, $\beta_1$) or the hot ($\nu=2$, $\beta_2<\beta_1$) reservoir, with increments $d^{(1)}_{\bm s'\bm s}=1$ for the flip $-1\to+1$ and $d^{(2)}_{\bm s'\bm s}=1$ for $+1\to-1$ (solid arrows). For $F>0$ the force favors this cycle over the reverse one (dashed arrows).}
    \label{fig_system}
\end{figure*}

Fig.~\ref{fig_system} shows the schematics of our system, the different
studied cases and the role of the driving.

The time evolution of the probability $p_s(t)$ of the system being in configuration $s$ at time $t$ is governed by the master equation
\begin{equation}
    \dot{p}_s(t)=\sum_{\nu}\sum_{s^\prime\neq s} J^{(\nu)}_{ss^\prime}(t),
    \label{eq:pAB}
\end{equation}
where the probability currents are given by
\begin{equation}
J^{(\nu)}_{ss^\prime}(t) = \omega^{(\nu)}_{s s^\prime} p_{s^\prime}(t) - \omega^{(\nu)}_{s^\prime s} p_s(t).
\label{eq:Jnu}
\end{equation}
Since $\omega^{(\nu)}_{ss'}\,\omega^{(\nu)}_{s's}=1$
and by resorting to the identity
$A-B=2\sqrt{AB}\,\sinh\left(\ln \sqrt{A/B}\right)$
holding valid for any $A,B>0$,
the probability current can also be expressed as
\begin{eqnarray}
J^{(\nu)}_{ss'}(t)&=&2\sqrt{p_s(t)\,p_{s'}(t)}\,\sinh\Phi^{(\nu)}_{ss'}(t)\nonumber\\
\Phi^{(\nu)}_{ss'}(t)&=&\frac12\ln\frac{p_{s'}(t)}{p_s(t)}-\frac{\beta_\nu Q^{(\nu)}_{ss'}}{2},
\label{eq:Jgeneral}
\end{eqnarray}
where $\Phi^{(\nu)}_{ss'}(t)$ is half the logarithm of the ratio between the forward ($s'\rightarrow s$) and backward ($s\rightarrow s'$) fluxes. Such a form holds at any time and will be useful for expressing the thermodynamic quantities in the steady state.

\subsection{Exact mapping into equilibrium dynamics}
The  simultaneous contact between thermal baths, constituting  the fast-switching limit of a sequential contact protocol,
is important not only for its simplicity but also it admits an exact
mapping into equilibrium dynamics ~\cite{mamede2025exact}.
From Eqs.~(\ref{eq:Jgeneral}) the nonequilibrium steady state (NESS) regime, $p^{\rm st}_{s}=\lim_{t\rightarrow\infty} p_s(t)$, is marked by
$J^{(1)}_{ss^\prime}=-J^{(2)}_{ss^\prime}\neq 0$ for all $s\neq s^\prime$
and hence the relation arises
\begin{equation}
    \frac{p^{\rm st}_{s^\prime}}{p^{\rm st}_{s}} = \frac{\omega^{(1)}_{s^\prime s} + \omega^{(2)}_{s^\prime s}}{\omega^{(1)}_{s s^\prime} + \omega^{(2)}_{s s^\prime}}
    =e^{-\frac{1}{2}\left(\beta_1 Q^{(1)}_{s^\prime s}+\beta_2 Q^{(2)}_{s^\prime s}\right)},
    \label{eq:gdb}
\end{equation}
where the identity $e^{-(x+y)}=\left(e^{-x}+e^{-y}\right)/\left(e^{x}+e^{y}\right)$ were used.

Note that the driving plays the role of a magnetic field that depends on the reservoir. Since $d^{(1)}_{s^\prime s}=-d^{(2)}_{s^\prime s}=(s^\prime_i-s_i)/2$ for the flip $s_i\to -s_i$, the heat given by Eq.~(4) can be written as $Q^{(\nu)}_{s^\prime s}=E^{(\nu)}_{s^\prime}-E^{(\nu)}_{s}$, where
\begin{equation}
E^{(\nu)}_s=E_s-h^{(\nu)}\sum_{i=1}^{N}s_i,\qquad h^{(1)}=\frac{F}{2},\quad h^{(2)}=-\frac{F}{2}.
\label{eq:hnu}
\end{equation}
Hence, transitions due to the cold (hot) reservoir are subjected to a field favoring spins up (down). 
By inserting Eq.~\eqref{eq:hnu} into Eq.~\eqref{eq:gdb}, the NESS probability distribution acquires the form
\begin{equation}
    p^{\rm st}_{s} = \frac{1}{Z_{12}}\,e^{-\frac{1}{2}\left(\beta_1 E^{(1)}_s+\beta_2 E^{(2)}_s\right)}
    \qquad
    Z_{12} = \sum_s e^{-\frac{1}{2}\left(\beta_1 E^{(1)}_s+\beta_2 E^{(2)}_s\right)},
    \label{eq:psinf}
\end{equation}
where  the term in parentheses is equivalent to the equilibrium
case  as  $\bar\beta E_s-\tilde h\sum_{i=1}^{N}s_i$ with effective field $\tilde h=\Delta\beta F/4$. Despite such equivalence, the probability distribution is out of equilibrium in which the  thermal equilibrium is only reached when $\Delta\beta=0$ and $F=0$.
\subsection{Exact relations for thermodynamic properties}
We now turn to the model thermodynamic properties at the NESS.
From Eqs.~(\ref{eq:Jgeneral}) and (\ref{eq:gdb}), both $J^{(1)}_{ss'}$ and $\Phi_{ss'}$ read
\begin{eqnarray}
J^{(1)}_{ss'}&=&2\sqrt{p^{\rm st}_s\,p^{\rm st}_{s'}}\;\sinh\Phi_{ss'},\\
\Phi_{ss'}&=&\frac{\bar\beta F\Delta M_{ss'}}{4}-\frac{\Delta\beta\,\Delta E_{ss'}}{4},
\label{phiss}
\end{eqnarray}
respectively, and 
$\Delta M_{ss'}=M_s-M_{s'}$ denotes the change in the total magnetization $M_s=\sum_{i=1}^N s_i$ in the transition $s'\rightarrow s$. Since $s$ and $s'$ differ by a single spin flip, $\Delta M_{ss'}=+2$ ($-2$) for a flip $-1\rightarrow+1$ ($+1\rightarrow-1$).

From the entropy production (per site) defined as \cite{schnakenberg1976network}
\begin{equation}
\langle\dot\sigma\rangle\equiv \frac{1
}{N}\sum_{\nu=1}^2\sum_{(s'>s)}J^{(\nu)}_{s',s}\ln\frac{\omega^{(\nu)}_{s',s}}{\omega^{(\nu)}_{s,s'}},
    \label{SS_General_Res}
\end{equation}
and by plugging Eq.~(\ref{transition}),~(\ref{heat1}) and (\ref{eq:Jgeneral}) into  Eq.~(\ref{SS_General_Res})
one arrives at the Clausius relation $\langle\dot\sigma\rangle=-\beta_1\dot Q_1-\beta_2\dot Q_2\ge 0$, 
where  $\dot Q_\nu$'s per site are given by
\begin{eqnarray}
\label{eq:ssimp}
\dot Q_1&=&\frac{1
}{N}\sum_{\langle s,s'\rangle}J^{(1)}_{ss'}\left(\Delta E_{ss'}-\frac{F}{2}\Delta M_{ss'}\right),\\
\dot Q_2&=&-\frac{1
}{N}\sum_{\langle s,s'\rangle}J^{(1)}_{ss'}\left(\Delta E_{ss'}+\frac{F}{2}\Delta M_{ss'}\right),\\
\langle\dot\sigma\rangle&=&\frac{8
}{N}\sum_{\langle s,s'\rangle}\sqrt{p^{\rm st}_s\,p^{\rm st}_{s'}}\;\Phi_{ss'}\sinh\Phi_{ss'}.
\label{eq:Qsimp}
\end{eqnarray}

The power per site then acquires the simple expression:
\begin{equation}
\mathcal{P}=\frac{2F
}{N}\sum_{\langle s,s'\rangle}\Delta M_{ss'}\sqrt{p^{\rm st}_sp^{\rm st}_{s'}}\,\sinh\Phi_{ss'}.
\label{eq:Psimp}
\end{equation}                                                             Since Eqs.~(\ref{eq:ssimp})-(\ref{eq:Psimp}) involve sums over all pairs of configurations, it is convenient to express them in terms of single-site quantities. Let $\Delta E^{(i)}_{+-}=2\sum_{\delta=1}^{k}J_{i,i+\delta}s_{i+\delta}$ be the energy difference of the flip $s_i=-1\rightarrow+1$, which depends only on the neighbors of $s_i$. By collecting the terms of Eq.~(\ref{eq:psinf}) that depend on $s_i$, the conditional probability of $s_i$, given its neighbors, reads $p^{\rm st}(s_i|\{s_{i+\delta}\})=e^{\theta_i s_i}/(2\cosh\theta_i)$, so that $\langle s_i\rangle_{\{s_{i+\delta}\}}=\tanh\theta_i$, where
\begin{equation}
\theta_i=\frac{\Delta\beta F}{4}-\frac{\bar\beta\,\Delta E^{(i)}_{+-}}{2},\qquad
\phi_i=\frac{\bar\beta F}{2}-\frac{\Delta\beta\,\Delta E^{(i)}_{+-}}{4}.
\label{eq:thphi_i}
\end{equation}
By grouping the transitions associated with the flip of $s_i$, its current reads $J^{(1)}_{s_i}=\langle{\sinh\phi_i/\cosh\theta_i}\rangle$, and the thermodynamic quantities {per site} become
\begin{eqnarray}
\dot Q_1&=&\frac{1}{N}\sum_{i=1}^{N}\left\langle\big(\Delta E^{(i)}_{+-}-F\big)\frac{\sinh\phi_i}{\cosh\theta_i}\right\rangle,\label{eq:Q1lat}\\
\dot Q_2&=&-\frac{1}{N}\sum_{i=1}^{N}\left\langle\big(\Delta E^{(i)}_{+-}+F\big)\frac{\sinh\phi_i}{\cosh\theta_i}\right\rangle,\\
\langle\dot\sigma\rangle&=&\frac{4}{N}\sum_{i=1}^{N}\left\langle\phi_i \frac{\sinh\phi_i}{\cosh\theta_i}\right\rangle,\\
\mathcal{P}&=&\frac{2F}{N}\sum_{i=1}^{N}\left\langle \frac{\sinh\phi_i}{\cosh\theta_i}\right\rangle
\label{eq:lattice_thermo}
\end{eqnarray}
where $\langle\cdots\rangle$ denotes the average over $p^{\rm st}_s$.

In this work, we investigate how interactions, energetic frustration, and the nature of the ordered phase (ferromagnetic, ferrimagnetic, or frustrated) shape the thermodynamics  and determine whether they can operate as heat engines. The engine regime is characterized by $\mathcal{P}<0$ and $\dot Q_2>0$. Efficiency in such a case is given by
\begin{equation}
    \eta=-\frac{\mathcal{P}}{\dot Q_2},
    \label{power}
\end{equation}
where the second law implies $\eta\leq\eta_C=1-\beta_2/\beta_1$.

\section{ All-to-all interactions}
The first analysis is devoted to all-to-all description.
In such case, the state of the system is specified by  $N_{\pm}^{(\alpha)}$ at each state, which can be related with the sublattice magnetization
$M_\alpha=N_{+}^{(\alpha)}-N_{-}^{(\alpha)}$ (with $N^{(\alpha)}=N_{+}^{(\alpha)}+N_{-}^{(\alpha)}=N/3$). From Eq.~(\ref{General_Energy}),
the system energy  is given by
\begin{equation}
    E(M_A,M_B,M_C)=\frac{1}{N}\left(J_{AB}M_AM_B+J_{BC}M_BM_C+J_{CA}M_CM_A\right),
    \label{hamilton}
\end{equation}
where  $J_{\alpha\alpha'}=J_{\alpha'\alpha}$ and a spin flip  implies the magnetization changes from $M_\alpha$ to $M_\alpha\pm2$. 
Since we are interested in the collective regime and phase
transitions, we shall
curb our analysis to the limit
$N\rightarrow \infty$. By introducing the sublattice densities $\bar n_{\pm}^{(\alpha)}=\langle N_{\pm}^{(\alpha)}\rangle/N$, with $\bar n_{+}^{(\alpha)}+\bar n_{-}^{(\alpha)}=1/3$. The time evolution
of density $\dot{\bar n}_{+}^{(\alpha)}$ for the sublattice $\alpha$ is governed by the master equation
\begin{equation}
    \dot{\bar n}_{+}^{(\alpha)}=\sum_{\nu=1}^{2}J_{+-}^{(\alpha,\nu)},
    \label{master}
\end{equation}
where  the probability current 
$J_{+-}^{(\alpha,\nu)}$ is given by
\begin{equation}
J_{+-}^{(\alpha,\nu)}=\omega_{+-}^{(\alpha,\nu)}\left(\tfrac{1}{3}-\bar n_{+}^{(\alpha)}\right)-\omega_{-+}^{(\alpha,\nu)}\bar n_{+}^{(\alpha)}, \qquad  \omega_{+-}^{(\alpha,\nu)}=\Gamma e^{-\frac{\beta_\nu}{2}Q^{(\alpha,\nu)}_{+-}}
\label{j+-}
\end{equation}
where $Q^{(\alpha,\nu)}_{+-}=\Delta E^{(\alpha)}_{+-}+(-1)^{\nu}F$ is heat exchanged with reservoir $\nu$ in the flip $-1\rightarrow+1$   of a spin of sublattice $\alpha$ with energy differences reading 
\begin{equation}
    \Delta E_{+-}^{(\alpha)}=2\sum_{\alpha'\neq\alpha}J_{\alpha\alpha'}m_{\alpha'}.
    \label{deltaE}
\end{equation}

By introducing the sublattice magnetizations $m_\alpha=\bar n_{+}^{(\alpha)} -\bar n_{-}^{(\alpha)}$ (and $m=\sum_\alpha m_\alpha$),  the right side of  Eq.~(\ref{master})  is given by
\begin{equation}
J^{(\alpha,\nu)}_{+-}=-\left[\frac{1}{3}\sinh\left(\frac{\beta_\nu Q^{(\alpha,\nu)}_{+-}}{2}\right)+m_\alpha\cosh\left(\frac{\beta_\nu Q^{(\alpha,\nu)}_{+-}}{2}\right)\right],
\label{jalpha}
\end{equation}
 where the relation
${\bar n}_{\pm}^{(\alpha)}=(1/3\pm m_\alpha)/2$ was used.
Since $J^{(\alpha,2)}_{+-}=-J^{(\alpha,1)}_{+-}$ in the steady state, the heat fluxes, given by $\dot Q_\nu=\sum_{\alpha}J^{(\alpha,\nu)}_{+-}\,Q^{(\alpha,\nu)}_{+-}$ becomes
$\dot Q_1=\sum_\alpha J^{(\alpha,1)}_{+-}\big(\Delta E^{(\alpha)}_{+-}-F\big)$ and
$\dot Q_2=-\sum_\alpha J^{(\alpha,1)}_{+-}\big(\Delta E^{(\alpha)}_{+-}+F\big)$
and hence the power reads $\mathcal{P}=-(\dot Q_1+\dot Q_2)=2F\sum_\alpha J^{(\alpha,1)}_{+-}$.

\subsection{Frustrated case}
In terms of sublattice magnetizations, the steady state regime,
obtained from Eq.~(\ref{master}) $\dot{\bar n}_{+}^{(\alpha)}=0$ (for $\alpha \in \{A,B,C\}$) is given by the equations
of state
\begin{equation}
    \begin{aligned}
        m_A &= \frac{1}{3} \tanh\left[ -J \bar{\beta} (m_C + m_B) + \frac{\Delta\beta F}{4} \right], \\
        m_B &= \frac{1}{3} \tanh\left[ -J \bar{\beta} (m_A + m_C) + \frac{\Delta\beta F}{4} \right], \\
        m_C &= \frac{1}{3} \tanh\left[ -J \bar{\beta} (m_A + m_B) + \frac{\Delta\beta F}{4} \right],
    \end{aligned}
    \label{eq:mapped-systemf}
\end{equation}

Alternatively, we derive the nonequilibrium steady state (NESS) 
by resorting to Eq.~(\ref{eq:psinf}) where $Z_{12}$ is expressed
in terms of the functional $g_{12}$ as $N \to \infty$:
\begin{equation}
    Z_{12} = \int \int \int dm_A dm_B dm_C \exp\left[ -N g_{12}(m_A, m_B, m_C) \right],
\end{equation}
where the functional $g_{12}$ is given by
\begin{equation}
    g_{12} = \bar{\beta} J(m_A m_B + m_B m_C + m_A m_C) - \frac{\Delta\beta F}{4} \sum_{\alpha} m_\alpha - \sum_{\alpha} S(m_\alpha).
    \label{eq:g12_appendix2}
\end{equation}
with $S(m_\alpha)$ reading
\begin{equation}
    \begin{aligned}
    S(m_\alpha) = &- \frac{1}{2}\left(\frac{1}{3} + m_\alpha\right) \ln\left[ \frac{3}{2}\left(\frac{1}{3} + m_\alpha\right) \right]\\
    &- \frac{1}{2}\left(\frac{1}{3} - m_\alpha\right) \ln\left[ \frac{3}{2}\left(\frac{1}{3} - m_\alpha\right) \right].
    \end{aligned}
\end{equation}
By minimizing $g_{12}$ with respect to $m_A,m_B$ and $m_C$ 
we arrive at the order-parameter relations Eq.~(\ref{eq:mapped-systemf}).

In the steady state, $3m_\alpha=\tanh\theta_\alpha$, and Eq.~(\ref{jalpha}) reduces to $J^{(\alpha,1)}_{+-}=\sinh\phi_\alpha/(3\cosh\theta_\alpha)$.
By expressing
$Q^{(\alpha,\nu)}_{+-}$ in terms of sublattice magnetizations
and plugging in the previous expression of $\dot Q_\nu$'s,
heat fluxes and power for the frustrated case are  given by
\begin{align}
\dot Q_1&=-\frac{1}{3}\sum_{\alpha}\Big(F-2J\sum_{\beta\neq\alpha}m_\beta\Big)
\frac{\sinh\phi_\alpha}{\cosh\theta_\alpha},
\label{eq:Q1_frust}\\
\dot Q_2&=-\frac{1}{3}\sum_{\alpha}\Big(F+2J\sum_{\beta\neq\alpha}m_\beta\Big)
\frac{\sinh\phi_\alpha}{\cosh\theta_\alpha},
\label{eq:Q2_frust}\\
{\cal P}&=\frac{2F}{3}\sum_{\alpha}
\frac{\sinh\phi_\alpha}{\cosh\theta_\alpha},
\label{eq:P_frust}
\end{align} and           
\begin{equation}
\langle\dot\sigma\rangle=\frac{4}{3}\sum_{\alpha}\phi_\alpha\frac{\sinh\phi_\alpha}{\cosh\theta_\alpha},
\label{eq:sigma_frust}
\end{equation}where
\begin{equation}
\theta_\alpha=\frac{\Delta\beta F}{4}-\bar\beta J\sum_{\beta\neq\alpha}m_\beta ,\qquad \phi_\alpha=\frac{\bar\beta F}{2}-\frac{\Delta\beta J}{2}\sum_{\beta\neq\alpha}m_\beta ,
\label{eq:m_frust}
\end{equation}
with $\alpha\in\{A,B,C\}$.

\subsection{Ferrimagnetic case}

In a similar fashion,  the ferrimagnetic equations of state {are obtained by minimizing the functional} $ g_{12}$ with respect to $m_\alpha (\alpha \in \{A,B,C\})$:
\begin{equation}
    g_{12} = \bar{\beta} J(m_A m_B + m_B m_C - m_A m_C) - \frac{\Delta\beta F}{4} \sum_{\alpha} m_\alpha - \sum_{\alpha} S(m_\alpha),
    \label{eq:g12_appendix}
\end{equation}
 leading to the following order-parameter relations: 
\begin{equation}
    \begin{aligned}
        m_A &= \frac{1}{3} \tanh\left[ J \bar{\beta} (m_C - m_B) + \frac{\Delta\beta F}{4} \right], \\
        m_B &= \frac{1}{3} \tanh\left[ -J \bar{\beta} (m_A + m_C) + \frac{\Delta\beta F}{4} \right], \\
        m_C &= \frac{1}{3} \tanh\left[ J \bar{\beta} (m_A - m_B) + \frac{\Delta\beta F}{4} \right].
    \end{aligned}
    \label{eq:mapped-system}
\end{equation}

 Since $ Q_{+-}^{(A,\nu)} = 2J(m_B - m_A)+(-1)^{\nu}F$, $ Q_{+-}^{(B,\nu)} = 4J m_A+(-1)^{\nu}F$ in
the ferrimagnetic phase, 
inserting them into Eqs.~(\ref{j+-}) and (\ref{jalpha}) yields
\begin{align}
\dot Q_1&=-\frac{1}{3}\left\{2\big[F-2J(m_B-m_A)\big]\frac{\sinh\phi_A}{\cosh\theta_A}
+\big(F-4Jm_A\big)\frac{\sinh\phi_B}{\cosh\theta_B}\right\},
\label{eq:Q1_ferri_AB}\\
\dot Q_2&=-\frac{1}{3}\left\{2\big[F+2J(m_B-m_A)\big]\frac{\sinh\phi_A}{\cosh\theta_A}
+\big(F+4Jm_A\big)\frac{\sinh\phi_B}{\cosh\theta_B}\right\}\\
{\cal P}&=\frac{2F}{3}\left[2\frac{\sinh\phi_A}{\cosh\theta_A}+\frac{\sinh\phi_B}{\cosh\theta_B}\right],
\label{eq:Q2_ferri_AB}
\end{align}
and \begin{equation}
\langle\dot\sigma\rangle=\frac{4}{3}\left[2\phi_A\frac{\sinh\phi_A}{\cosh\theta_A}+\phi_B\frac{\sinh\phi_B}{\cosh\theta_B}\right],
\label{eq:sigma_ferri}
\end{equation} where
\begin{align}
\theta_A&=\theta_C=\frac{\Delta\beta F}{4}-\bar\beta J\,(m_B-m_A), \nonumber\\
\phi_A&=\phi_C=\frac{\bar\beta F}{2}-\frac{\Delta\beta J}{2}\,(m_B-m_A),\label{eq:thphi_ferri_AB}\nonumber\\
\theta_B&=\frac{\Delta\beta F}{4}-2\bar\beta J\,m_A, \nonumber\\
\phi_B&=\frac{\bar\beta F}{2}-\Delta\beta J\,m_A.
\end{align}

\subsection{Ferromagnetic case}
Last we derive the main relations for the  ferromagnetic case ($J_{AB}=J_{BC}=J_{CA}=-J$), expressed via functional $g_{12}$  given by
\begin{equation}
    g_{12} = -\bar{\beta} J(m_A m_B + m_B m_C + m_A m_C) - \frac{\Delta\beta F}{4} \sum_{\alpha} m_\alpha - \sum_{\alpha} S(m_\alpha).
    \label{eq:g12_ferro}
\end{equation}
Corresponding minimizations with respect to $m_A,m_B$ and $m_C$
provide the  equations of state
\begin{equation}
    \begin{aligned}
        m_A &= \frac{1}{3} \tanh\left[ J \bar{\beta} (m_C + m_B) + \frac{\Delta\beta F}{4} \right], \\
        m_B &= \frac{1}{3} \tanh\left[ J \bar{\beta} (m_A + m_C) + \frac{\Delta\beta F}{4} \right], \\
        m_C &= \frac{1}{3} \tanh\left[ J \bar{\beta} (m_A + m_B) + \frac{\Delta\beta F}{4} \right].
    \end{aligned}
    \label{eq:mapped-system-ferro}
\end{equation}

The symmetry between sublattices implies that $m_A = m_B = m_C=m$ and thus the steady state regime satisfies the standard Ising model like relation
\begin{eqnarray}
   m&=&\frac{1}{3}\tanh \left(2J {\bar \beta}m +\frac{1}{4}  \Delta \beta F\right).
   \label{mfe}
\end{eqnarray}



Expressions for thermodynamic quantities can be derived from the heat fluxes $\dot Q_\nu$, given by
\begin{equation}
\dot Q_\nu=\left[(-1)^{\nu}4Jm-F\right]\frac{\sinh\phi}{\cosh\theta},
\label{qnuferro}
\end{equation}
where
\begin{equation}
\theta=\frac{\Delta\beta F}{4}+2\bar\beta Jm,\qquad
\phi=\frac{\bar\beta F}{2}+\Delta\beta Jm.
\label{thetaphiferro}
\end{equation}
By using the relations $\mathcal{P}=-(\dot Q_1+\dot Q_2)$ and $\langle\dot\sigma\rangle=-(\beta_1\dot Q_1+\beta_2\dot Q_2)$, the power and the entropy production read
\begin{equation}
\mathcal{P}=2F\,\frac{\sinh\phi}{\cosh\theta},\qquad
\langle\dot\sigma\rangle=4\phi\,\frac{\sinh\phi}{\cosh\theta}.
\label{powf}
\end{equation}
We close this section by showing that the main previous expressions for thermodynamic quantities can be written in a common way. By defining
\begin{eqnarray}
\theta_\alpha&=&\frac{\Delta\beta F}{4}-\frac{\bar\beta\,\Delta E^{(\alpha)}_{+-}}{2}\label{eq:thalpha}\\
\phi_\alpha&=&\frac{\bar\beta F}{2}-\frac{\Delta\beta\,\Delta E^{(\alpha)}_{+-}}{4}\\
S_\alpha&=&\frac{\sinh\phi_\alpha}{\cosh\theta_\alpha}.
\label{46}
\end{eqnarray}
with $\Delta E^{(\alpha)}_{+-}$ given by Eq.~(\ref{deltaE}). The power and the entropy production then read
\begin{equation}
\mathcal{P}=\frac{2F}{3}\sum_\alpha S_\alpha,\qquad
\langle\dot\sigma\rangle=\frac43\sum_\alpha\phi_\alpha S_\alpha.
\label{qf}
\end{equation}
Note that, for the ferromagnetic case, in which $m_A=m_B=m_C$ and the system is described by a single flux, one has $S_\alpha=S$, and the power and the dissipation are proportional to each other, $\langle\dot\sigma\rangle=2(\phi/F)\mathcal{P}$.

It is worth mentioning that Eq.~(\ref{qf})  can be obtained from Eqs.~\CEF{(\ref{eq:Q1lat})--(\ref{eq:lattice_thermo})} in the all-to-all limit, in which each spin interacts with all spins of the other sublattices through couplings scaled by $1/N$. 
\section{Main results for all-to-all interactions}
\label{sec:main_results}

\subsection{Phase diagrams}

\begin{figure*}[!t]
    \centering
        \includegraphics[scale=0.35]{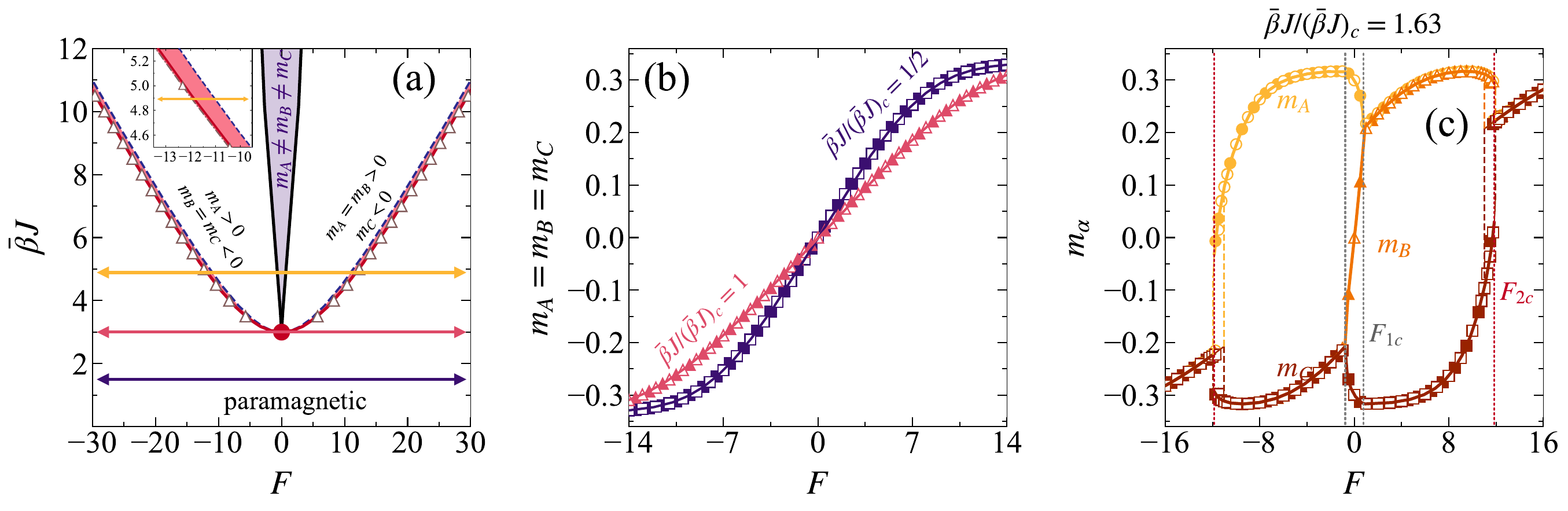}
\caption{Frustrated case ($J_{AB}=J_{BC}=J_{CA}=J$) for $\beta_1=2$ and $\beta_2=1$. (a) Phase diagram in the $(F,\bar\beta J)$ plane. The shaded region corresponds to the phase $m_A\neq m_B\neq m_C$, bounded by continuous transitions (black lines) toward the phases $m_A=m_B>0$, $m_C<0$ ($F=F_{1c}>0$) and $m_A>0$, $m_B=m_C<0$ ($F=-F_{1c}<0$). Red lines denote the discontinuous transitions $|F_{2c}|$ to the paramagnetic phase, dashed lines the paramagnetic spinodals, and hatched areas the coexistence regions. The full circle marks the critical point $(\bar\beta J)_c=3$, and horizontal lines indicate the cuts shown in panels (b) and (c). (b) and (c) depict the magnetization versus $F$ for $\bar\beta J/(\bar\beta J)_c=0.5,1$ 
and $\bar\beta J/(\bar\beta J)_c={1.63}$, respectively. }
    \label{fig_mamb_beta}
\end{figure*}

\begin{figure*}[!t]
    \centering
        \includegraphics[scale=0.35]{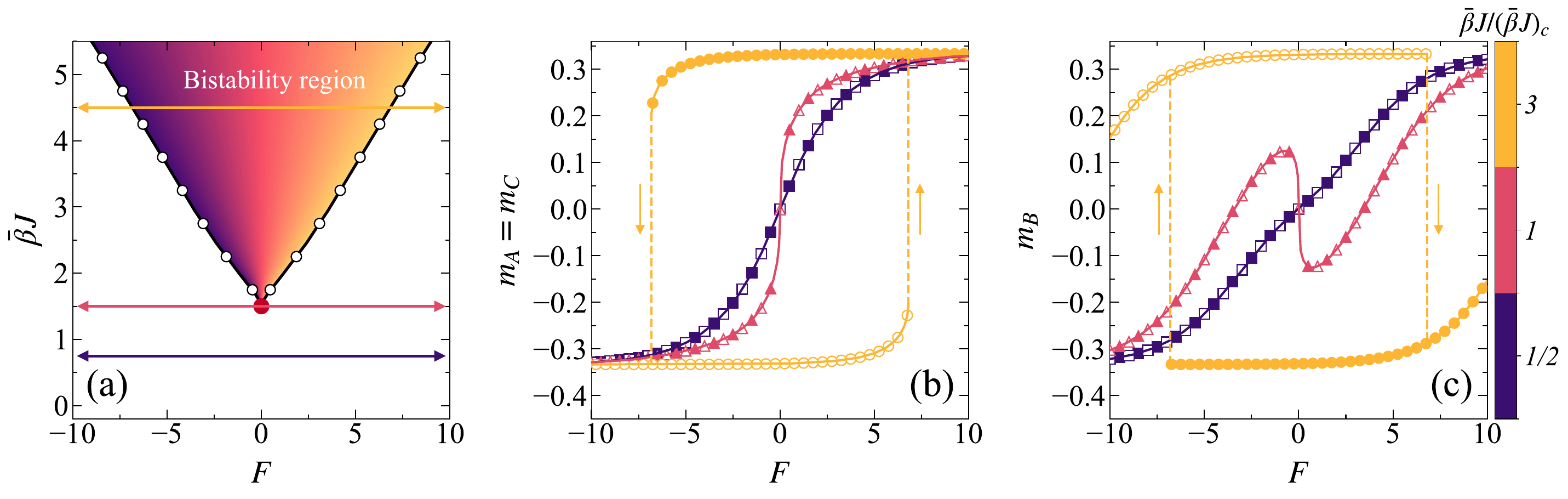}
\caption{Ferrimagnetic case ($J_{AB}=J_{BC}=J$, $J_{CA}=-J$) for $\beta_1=2$ and $\beta_2=1$. (a) Phase diagram in the $(F,\bar\beta J)$ plane. The shaded area denotes the bistability region, bounded by the spinodal lines and ending at the critical point $(\bar\beta J)_c=3/2$ (full circle). Horizontal lines indicate the cuts shown in panels (b) and (c). (b) $m_A=m_C$ and (c) $m_B$ versus $F$ for $\bar\beta J/(\bar\beta J)_c=0.5$, $1$ and $3$. Vertical dashed lines mark the spinodal points, and arrows indicate the direction of the jumps between branches.}
\label{fig_mamb_1}
\end{figure*}

\begin{figure}[!htb]
    \centering
    \includegraphics[width=0.5\textwidth]{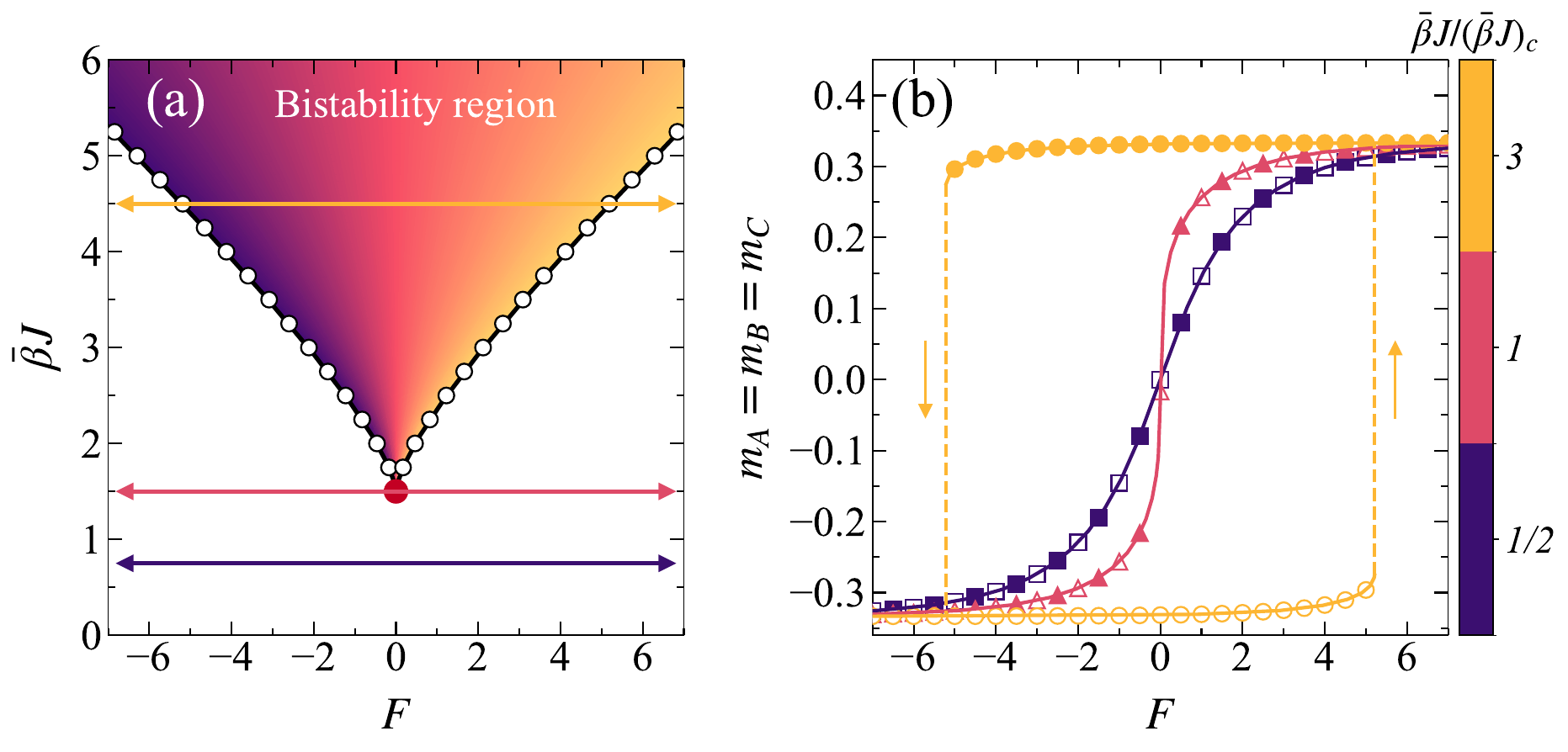}
\caption{Ferromagnetic case ($J_{AB}=J_{BC}=J_{CA}=-J$) for $\beta_1=2$ and $\beta_2=1$. (a) Phase diagram in the $(F,\bar\beta J)$ plane. Dashed lines denote the spinodals, which meet at the critical point $(\bar\beta J)_c=3/2$, and horizontal lines indicate the cuts shown in panel (b). (b) Magnetization ($m_A=m_B=m_C$) versus $F$ for $\bar\beta J/(\bar\beta J)_c=0.5$, $1$ and $3$. Vertical dashed lines mark the spinodal points, and arrows indicate the direction of the jumps between branches.}
    \label{ferro_phase}
\end{figure}

The all-to-all phase diagrams  are depicted
in Figs.~\ref{fig_mamb_beta}-\ref{ferro_phase}
for  frustrated, ferrimagnetic 
and ferromagnetic cases, respectively.
In all cases, for ${\bar\beta} J<(\bar \beta J)_c$ ($(\bar \beta J)_c$
denoting  the critical point)
the system is  constrained at the paramagnetic (disordered)
phase in which $m_A=m_B=m_C=0$.
A few comments about the critical points are in order.
In all cases, they are located via inspection
of equations of state and/or equivalently from the eigenvalues of  Jacobian
equation derived from the linear stability of the disordered solution. 
The frustrated case has a nondegenerate  and degenerate eigenvalues given by $-4(1+2\bar\beta J/3)<0$  and $4(\bar\beta J-3)/3$, respectively, such latter changing its sign at $(\bar\beta J)_c=3$.
The ferromagnetic and ferrimagnetic cases,  on the other hand, 
present two eigenvalues  being always negative
$-4(1+\bar\beta J/3)<0$, while  the third one, given by $8(\bar\beta J-3/2)/3$
changes its sign at the critical point $(\bar\beta J)_c=3/2$. 
It is worth noting that  all critical points are independent of $\Delta\beta$.
The fact of critical points for ferromagnetic and ferrimagnetic cases
are equal reflects the absence of frustration in the ferrimagnetic case: the transformation $m_B\to-m_B$ maps it onto the ferromagnetic case with a staggered driving.  Despite this, such mapping does not hold for the thermodynamic currents, since the driving enters the rates through the physical spin flips.

The frustrated phase diagram is richer (Fig.~\ref{fig_mamb_beta})
and distinct ordered phases emerge as $F$ is varied and ${\bar\beta} J>(\bar \beta J)_c$. For small $|F|$, the system exhibits a phase in
which all sublattices have different magnetizations $m_A\neq m_B\neq m_C$, which reduces to $(m,0,-m)$ at $F=0$. At $|F|=F_{1c}$, the system undergoes continuous phase transitions from the above to a phase  characterized by $m_A=m_B>0$, $m_C<0$ ($F>0$) and $m_A>0$, $m_B=m_C<0$ ($F<0$). For sufficient larger $|F|=|F_{2c}|$, such latter phase gives way to the paramagnetic phase through a discontinuous transition, located by the equality of $g_{12}$ and accompanied by a coexistence region bounded by the paramagnetic and ordered spinodals.

The phase diagrams for  ferrimagnetic and ferromagnetic cases are akin  
{(Figs.~~\ref{fig_mamb_1} and \ref{ferro_phase})} and characterized by  ordered phases with opposite orientations, $m>0$ and $m<0$ (ferromagnetic) or $m_A=m_C>0$, $m_B<0$ and the reverse (ferrimagnetic), respectively.
Both of them are separated by a line of discontinuous transition $\bar \beta J>(\bar \beta J)_c$ ending at the critical point $(\bar \beta J)_c$.


\subsection{Heat engine operations}\label{IVB}
\begin{figure}[!htb]
    \centering
    \includegraphics[width=0.5\textwidth]{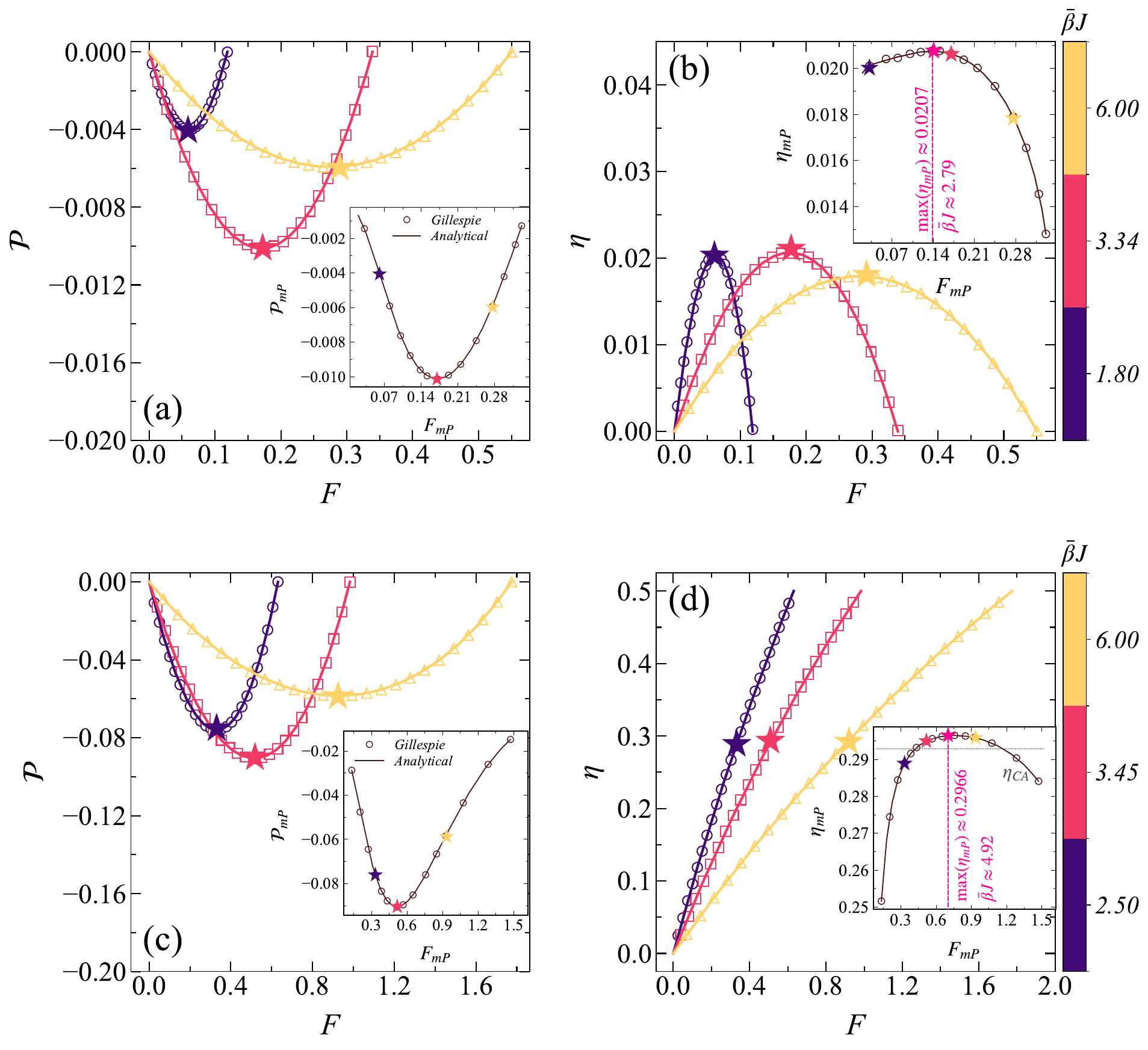}
    \caption{ The depiction of power $\mathcal{P}$ [(a), (c)] and efficiency $\eta$ [(b), (d)] versus $F$, along the metastable branches $m_A=m_C<0<m_B$ (ferrimagnetic) and $m<0$ (ferromagnetic), for $\bar\beta J=1.80$, $3.34$ and $6.00$ (ferrimagnetic) and $2.50$, $3.45$ and $6.00$ (ferromagnetic). Lines: analytical results; symbols: Gillespie simulations (for a large system size $N=15000$). Stars mark the maximum power $\mathcal{P}_{mP}$. Curves end at the stall force $F^*$, where $\mathcal{P}=0$ but $\langle\dot\sigma\rangle>0$ (ferrimagnetic), or where $\mathcal{P}$ and $\langle\dot\sigma\rangle$ vanish and $\eta=\eta_C$ (ferromagnetic). Insets: $\mathcal{P}_{mP}$ [(a), (c)] and $\eta_{mP}$ [(b), (d)] versus $F_{mP}$, for $1.55\le\bar\beta J\le10$ (ferrimagnetic) and $1.8\le\bar\beta J\le10$ (ferromagnetic).  {The largest $\eta^*_{mP}$} is $\simeq0.021$ (ferrimagnetic) and $\simeq0.297$ (ferromagnetic), the latter close to $\eta_{CA}\simeq0.293$ (dotted line). Parameters: $\beta_1=2$ and $\beta_2=1$ ($\eta_C=1/2$).}
    \label{fig_engines}
\end{figure}

The thermodynamics of above systems are more revealing and exhibiting
remarkable differences. While interactions and phase structures
allow ferromagnetic and ferrimagnetic cases to operate as a heat-engine,
they are absent for the frustrated case. Fig.~\ref{fig_engines} depicts some curves of power and efficiency
for ferrimagnetic [panels (a) and (b)] and ferromagnetic [panels (c) and (d)] cases, respectively.

Since the ferromagnetic case presents only one independent
flux, expressions become    simpler. In such case, the  
efficiency $\eta$ reads
\begin{equation}
    \eta = \frac{2 F}{F-4 J m}=\frac{\eta_C}{1-2\phi/(\beta_1F)}.
    \label{eferro}
\end{equation}
The system will operate as a heat engine provided $0<\eta<\eta_c$,
implying that 
\[
m< -\frac{\bar \beta F}{2\Delta \beta J}<0,
\]
and hence {$m<0$} for $F>0$ {(the opposite holds for $F<0$). Hence, the heat-engine operation is only possible along the branch antiparallel to the "effective" field $\Delta\beta F/4$, which exists solely within the bistable region and is metastable.}
In practice, such a branch can be accessed  by switching on the driving after ordering the system at $F=0$, or by reversing $F$ within the bistable region. In the all-to-all case, the lifetime of this branch diverges exponentially with $N$, so that it constitutes a genuine steady state in the thermodynamic limit.
It is possible to  derive  closed
expressions for optimal power, whether $F_{mP}$ ($J$ held fixed)
or simultaneous  $F^{*}_{mP}$ and $J^*$ providing
global optimal power ${\cal P}^*_{mP}$ with corresponding $\eta^*_{mP}$. In order to {derive} their expressions,
we introduce the variable $w\equiv-\operatorname{artanh}(3m)>0$  in such
a way Eq.~(\ref{powf}) is rewritten as
\begin{equation}
\mathcal{P}=-\frac{2F\sinh(bw-y)}{\cosh w},
\label{eq:Pfw}
\end{equation}
where   $\Delta\beta Jm+\bar\beta F/2=y-bw$ and $y=aF$ with
parameters $a$ and $b$  given by
\begin{equation}
a=\frac{\beta_1\beta_2}{\beta_1+\beta_2},\qquad b=\frac{\beta_1-\beta_2}{\beta_1+\beta_2}.
\label{ab}
\end{equation}

Note that Eq.~(\ref{eq:Pfw}) no longer involves the self-consistent equation. Setting $y\equiv aF$ and $z\equiv bw-y$, the {condition} $\partial_F\mathcal{P}=0$ provides $F_{mP}$ in which $\tanh z=y$.
The simultaneous optimization is obtained from previous
condition and $\partial_w\mathcal{P}=0$ in which $\tanh w=b/y$, respectively. By equalling them, one obtains the single transcendental equation,
\begin{equation}
\operatorname{artanh}y+y=b\,\operatorname{artanh}\!\left(\frac{b}{y}\right),\qquad b<y<1,
\label{eq:y}
\end{equation}
whose solution $y$ determines the optimal parameters:
\begin{equation}
F^*_{mP}=\frac{y}{a},\qquad m^*=-\frac{b}{3y},\qquad
(\bar\beta J)^*_{mP}=\frac{3y}{2b}\left[\operatorname{artanh}\!\left(\frac{b}{y}\right)+\frac{\Delta\beta\,y}{4a}\right],
\label{eq:opt}
\end{equation}
and the (global) maximum power:
\begin{equation}
{\cal P}^*_{mP}=-\frac{2}{a}\,\frac{y\sqrt{y^2-b^2}}{\sqrt{1-y^2}}.
\label{eq:Pmax}
\end{equation}
From Eq.~(\ref{eferro}) the efficiency along the metastable branch can be written as $\eta=\eta_C/[1-2\phi/(\beta_1F)]$, with $\phi=\Delta\beta Jm+\bar\beta F/2$.  At the simultaneous maximization point, $\phi=-\operatorname{artanh}y$, so that
\begin{equation}
\eta^*_{mP}=\frac{\eta_C}{1+(1-b)\,\dfrac{\operatorname{artanh}y}{y}}
=\frac{\eta_C}{2}+\frac{\eta_C^2}{8}+0.0715\eta^3_C+\mathcal{O}(\eta_C^4).
\label{eq:etastar}
\end{equation}
We pause to make a few comments about Eq.~(\ref{eq:etastar}). First, since $b=\eta_C/(2-\eta_C)$, the solution $y$ of Eq.~(\ref{eq:y}) depends solely on $\eta_C${, and so does $\eta^*_{mP}$}. Second, the particular choice of temperatures ($\beta_1=2$ and $\beta_2=1$) does not restrict the generality of the results for the efficiency, whereas $F^*_{mP}$ and $\mathcal{P}^*_{mP}$ also depend on the temperature scale through $a$. Third and last, up to second order in $\eta_C$, Eq.~(\ref{eq:etastar}) coincides with the Curzon--Ahlborn efficiency $\eta_{CA}=1-\sqrt{\beta_2/\beta_1}$, but $\eta^*_{mP}>\eta_{CA}$ at higher orders.
Insets of Figs.~\ref{fig_engines}(c) and (d) depict  optimal parameters, according to Eqs.~(\ref{eq:Pmax}) and (\ref{eq:etastar}).
Lastly, the system achieves 
ideal operation ($\eta=\eta_c$) along the metastable branch as $\phi=0$, that is,
\begin{equation}
3m=-\tanh\!\left(\frac{\beta_1\beta_2F}{\beta_1-\beta_2}\right)\CEF{.}
\end{equation}

The heat-engine regime of the ferrimagnetic case can be understood in a similar fashion  with the ferromagnetic case. 
Inspection of Eq.~(\ref{qf}) shows that  {this} case is characterized by two distinct {``fluxes''}, $S_A=S_C$ and $S_B$. The engine regime takes place along the metastable branch, $m_A=m_C<0$ and $m_B>0$ for $F>0$, in which $\phi_A=\phi_C<0$ and $\phi_B>0$ along this branch, implying
that while sublattices A and C generate power output, the  sublattice B only dissipates. It is delimited by $0<F<F^*$ ( both ${\cal P}=\eta=0$ at $F=0$ and $F=F^*$), where
$F^{*}$ reads
\[
F^{*}=\frac{1}{\bar\beta}\,\ln\!\left[
\frac{2\sqrt{1-9m_A^{2}}\;e^{\Delta\beta J(m_B-m_A)/2}+\sqrt{1-9m_B^{2}}\;e^{\Delta\beta J m_A}}
     {2\sqrt{1-9m_A^{2}}\;e^{-\Delta\beta J(m_B-m_A)/2}+\sqrt{1-9m_B^{2}}\;e^{-\Delta\beta J m_A}}.
\right]\]
The maximum power is reached at $F_{mP}\approx F^*/2$. For $\beta_1=2$ and $\beta_2=1$, the global maximum with respect to $F$ and $\bar\beta J$ yields $\mathcal{P}^*_{mP}\simeq-0.010$ and $\eta^*_{mP}\simeq0.021$ at $(\bar\beta J)^*\simeq3.34$ and $F^*_{mP}\simeq0.17$, about one order of magnitude smaller than $\mathcal{P}^*_{mP}\simeq-0.091$ and $\eta^*_{mP}\simeq0.295$ for the ferromagnetic case. The ideal efficiency requires $\phi_A=\phi_B=0$ simultaneously, i.e., $\theta_A=\theta_B=-aF/b$. Since $\theta_A\neq\theta_B$ along the metastable branch, $\eta<\eta_C$ and $\langle\dot\sigma\rangle>0$ for all $F$. Therefore, in contrast with the ferromagnetic case, ideal efficiencies are not possible for the ferrimagnetic one.

Unlike the ferromagnetic and ferrimagnetic cases, the frustrated case exhibits no heat-engine regime. A heuristic argument, {valid for $\bar\beta J\gg(\bar\beta J)_c$}, follows from Eq.~(\ref{eq:P_frust}). For $F>0$, a sublattice produces work ($S_\alpha<0$) only if $\theta_\alpha<-aF/b<0$, which requires $m_\alpha<0$, since $\theta_\alpha=\mathrm{artanh}(3m_\alpha)$. In contrast to the metastable branches of the ferromagnetic (three sublattices with $m_\alpha<0$) and ferrimagnetic (two sublattices with $m_\alpha<0$) cases, the frustrated case {has} at most one sublattice with $m_\alpha<0$. Deep in the ordered phase, such a sublattice is frozen ($|\theta_\alpha|\gg1$), and its contribution is exponentially small, $S_\alpha\sim e^{-(1-b)|\theta_\alpha|}$. The remaining sublattices either have $m_\alpha>0$ {($F_{1c}<F<F_{2c}$)} or, when the other two saturate with opposite magnetizations {($0<F<F_{1c}$)}, experience a vanishing $\Delta E^{(\alpha)}_{+-}$, behaving as free spins with $\theta_\alpha\simeq\Delta\beta F/4>0$. In both cases $\phi_\alpha>0$, and they only dissipate. Since the work extracted from a single frozen sublattice cannot compensate the dissipation of the others, $\mathcal{P}>0$. As verified for $\beta_1=2$ and $\beta_2=1$, $\mathcal{P}>0$ for all stable and metastable solutions of Eqs.~(\ref{eq:mapped-systemf}) in the range $0\le\bar\beta J\le12$ and $|F|\le30$, and the same holds for the lattice simulations for $0.3\le\bar\beta J\le2$ (not shown).
\subsection{Dissipation}

\begin{figure*}[!t]
    \centering
    \includegraphics[width=1\textwidth]{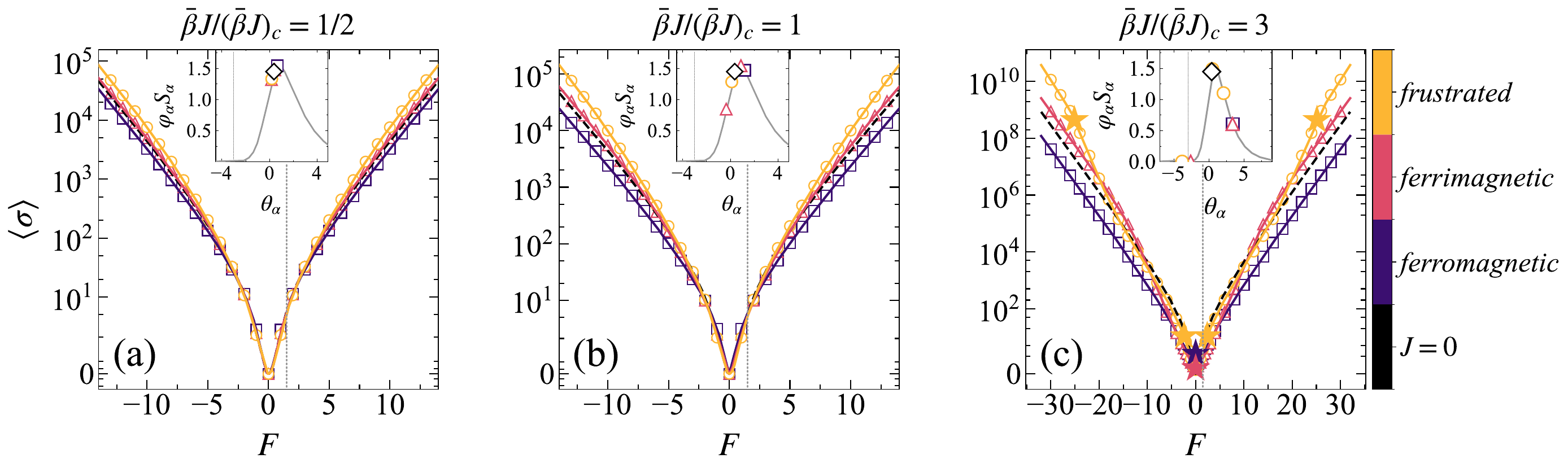}
\caption{Entropy production $\langle\dot\sigma\rangle$ versus $F$ for the stable phases of the ferromagnetic, ferrimagnetic, and frustrated cases, for (a) $\bar\beta J/(\bar\beta J)_c=0.5$, (b) $1$ and (c) $3$. Dashed lines correspond to the noninteracting case ($J=0$). In (c), stars mark the phase transitions: $\pm F_{1c}$ and $\pm F_{2c}$ for the frustrated case and $F=0$ for the ferromagnetic and ferrimagnetic ones. 
Insets: $\phi_\alpha S_\alpha$ versus $\theta_\alpha$ (see main text)  for $F=1.5$ (vertical dotted lines in the main panels), with symbols denoting the values of $\theta_\alpha$ for each case and diamonds the noninteracting case. Parameters: $\beta_1=2$ and $\beta_2=1$.}
\label{fig:sigma}
\end{figure*}

Fig.~\ref{fig:sigma} depicts the entropy production $\langle\dot\sigma\rangle$ versus $F$ for the stable phases of the three cases. In order to compare them consistently, the coupling is fixed at the same distance from the critical point, $\bar\beta J/(\bar\beta J)_c=0.5$ (paramagnetic phase), $\bar\beta J/(\bar\beta J)_c=1$ (critical point) and $\bar\beta J/(\bar\beta J)_c=3$ (ordered phase), and results are compared with the noninteracting case ($J=0$). A common pattern is found irrespective of $\bar\beta J/(\bar\beta J)_c$: for large $|F|$, the ferromagnetic case presents lower dissipation than the noninteracting system, whereas the ferrimagnetic and frustrated cases present higher dissipation. In the ordered phase, two additional features appear. For small $|F|$, ordered phases are more dissipative than the noninteracting system, since nonzero magnetizations give rise to a heat flux between the reservoirs even for $F=0$. For moderate $F$, all cases are less dissipative than the noninteracting system, the frustrated one being the most dissipative.

Such features follow from Eq.~(\ref{qf}), according to which $\langle\dot\sigma\rangle=\frac{4}{3}\sum_\alpha\phi_\alpha S_\alpha$, where each term  $\phi_\alpha S_\alpha$ can be rewritten as  $\phi_\alpha S_\alpha=(aF+b\theta_\alpha)\sinh(aF+b\theta_\alpha)/\cosh\theta_\alpha\ge0$ 
where $a$ and $b$ are given by Eq.~(\ref{ab})  and equations of state allow to rewrite $\theta_\alpha$ as
$\theta_\alpha=\mathrm{artanh}(3m_\alpha)$. 
As a consequence of the common form given by Eq.~(\ref{qf}), for a given $F$ the values of $\phi_\alpha S_\alpha$ for all cases, including the noninteracting one, lie on the same curve (insets of Fig.~\ref{fig:sigma}). The temperatures and the driving set the shape of such a curve, whereas the interactions only determine the position of each sublattice on it through $\theta_\alpha$ given by Eq.~\CEF{(\ref{eq:thalpha})}. In the paramagnetic phase [panel (a)], the sublattice magnetizations are mainly induced by the driving and $\bar\beta\,\Delta E^{(\alpha)}_{+-}/2\ll\Delta\beta F/4$, so that $\theta_\alpha\simeq\Delta\beta F/4$ for all cases and the points lie close to the noninteracting one. In the ordered phase [panel (c)], the sublattices are nearly saturated and, since the ferrimagnetic case maps onto the ferromagnetic one under $s_B\rightarrow-s_B$, sublattices $A$ and $C$ experience the same 
$\Delta E^{(\alpha)}_{+-}$ as in the ferromagnetic case, and their points coincide.
The critical point [panel (b)] corresponds to an intermediate situation, in which the magnetizations are neither negligible nor saturated. In such case, the interplay between the sublattice magnetizations and the driving is more significant, and the points are more spread along the curve.

For large $|F|$, all values of $\theta_\alpha$ lie beyond the maximum of $\phi_\alpha S_\alpha$, where it decreases with $\theta_\alpha$. Since ferromagnetic (antiferromagnetic) couplings shift $\theta_\alpha$ above (below) its noninteracting value $\Delta\beta F/4$, the former reduce the dissipation, whereas the latter enhance it. Conversely, for small $|F|$ ($|F|<F_{1c}$) deep in the ordered phase of the frustrated case, one sublattice behaves as a free spin ($\theta_\alpha\rightarrow\Delta\beta F/4$), since the other two saturate with opposite magnetizations, and hence energetic frustration prevents the suppression of the dissipation by the ordering.

\section{Main results for triangular lattices}
For the sake of comparison, we investigate the phase transitions and thermodynamic quantities for triangular lattices with periodic boundary conditions, using the Gillespie algorithm~\cite{gillespie1977exact} and, alternatively, the Metropolis algorithm~\cite{metropolis1953equation,landau2021guide} applied to the  distribution given by Eq.~(\ref{eq:psinf}). In the latter case, thermodynamic quantities are evaluated as ensemble averages from Eqs.~\CEF{(\ref{eq:Q1lat})--(\ref{eq:lattice_thermo})}.

The phase diagram of the frustrated case is depicted in Fig.~\ref{fig_frust_triangle}(a) {(Figs.~\ref{fig_lattice_ferri_ferri} and~\ref{fig_lattice_ferri_ferro} in Appendix~\ref{ap-lattice-ferri-ferro} show the ferrimagnetic and ferromagnetic cases)}, all for $L=54$.
They are similar to corresponding all-to-all ones{; in particular, the critical points $(\bar \beta J)_c$  of the ferromagnetic and ferrimagnetic cases coincide}.
However, there are two remarkable differences: critical points differ from their all-to-all counterparts, $(\bar\beta J)_c=\ln 3/4$\CEF{~\cite{wannier,houtappel1950}} instead of $3/2$ (ferrimagnetic and ferromagnetic) and $(\bar\beta J)_{c}\simeq0.744$\CEF{~\cite{Qian2004}} instead of $3$ (frustrated), and, unlike the all-to-all case, all phase transitions are continuous for the frustrated case for $\bar\beta J>(\bar\beta J)_{c}$.
By resorting
again to the exact mapping description, we see that results 
for the frustrated case agree very well with {Ref.~\cite{Qian2004}}, obtained from transfer-matrix techniques.

\begin{figure*}[!t]
    \centering
    \includegraphics[width=\textwidth]{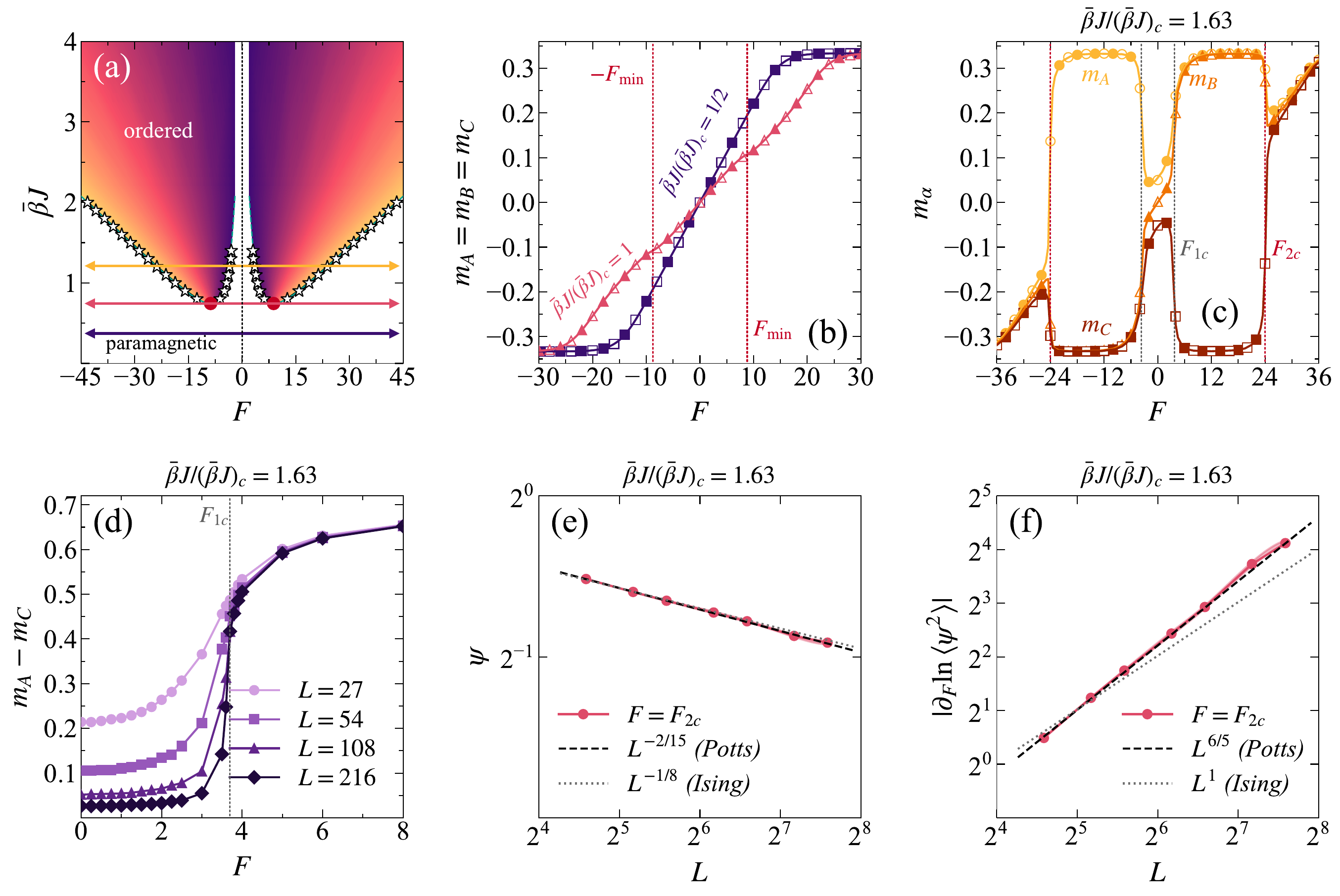}
  \caption{Frustrated case on the triangular lattice for $\beta_1=2$ and $\beta_2=1$. (a) Phase diagram in the $(F,\bar\beta J)$ plane, obtained from the maximum of order parameter variance via Gillespie (black line) and Metropolis (stars) dynamics, and from the transfer-matrix results of Ref.~\cite{Qian2004} (teal line). The shaded region denotes the ordered phase, and the red dots mark its lowest point, $(\bar\beta J)_{c}\simeq0.744$. (b) Sublattice magnetizations $m_\alpha$ versus $F$ for $\bar\beta J/(\bar\beta J)_{c}=1/2$ and $1$. (c) The same for $\bar\beta J/(\bar\beta J)_{c}={1.63}$, with dotted lines marking the continuous transitions $F_{1c}$ and $F_{2c}$. In (b) and (c), symbols and lines correspond to Metropolis and Gillespie dynamics, respectively ($N=54\times54$). (d) $m_A-m_C$ versus $F$ for $\bar\beta J/(\bar\beta J)_{c}=1.63$ and $L=27$ to $216$; the vertical line marks $F_{1c}$. (e), (f) Finite-size scaling at $F_{2c}=24$ for $\bar\beta J\simeq1.21$, with $L=24$ to $192$: (e) the depiction of order parameter $\psi=\tfrac32|m_A+\omega m_B+\omega^2m_C|$, with $\omega=e^{2\pi i/3}$, and (f) $|\partial_F\ln\langle\psi^2\rangle|$, which scale as $L^{-\beta/\nu}$ and $L^{1/\nu}$, respectively. Dashed and dotted lines correspond to the three-state Potts ($\beta/\nu=2/15$, $1/\nu=6/5$) and Ising ($\beta/\nu=1/8$, $1/\nu=1$) classes. The data give $\beta/\nu=0.134\pm0.002$ and $1/\nu=1.24\pm0.01$, consistent with the Potts universality class { within finite-size corrections}.}
    \label{fig_frust_triangle}
\end{figure*}

The magnetizations of the frustrated case along three points
of the phase diagram are shown in Fig.~\ref{fig_frust_triangle}. Such points are taken at $\bar\beta J/(\bar\beta J)_{c}=1/2$, $1$ and {$1.63$} (the cuts of Fig.~\ref{fig_mamb_beta}). In the former
case, $\bar \beta J\le(\bar \beta J)_c$ , all sub-lattices behave equivalent for all values of $F$ (panel $(b)$). 
At $\bar\beta J/(\bar\beta J)_c>1$ (here exemplified for $\bar\beta J/(\bar\beta J)_c={1.63}$), two sublattices saturate along the force and one against it for intermediate $|F|$, whereas the three become equal for large $|F|$. Continuous phase transitions yield at $F_{1c}\simeq3.7$ and $F_{2c}\simeq24$, in contrast with the first-order jumps at $|F_{2c}|$ for all-to-all interactions. Near $F=0$ the sorted magnetizations of the $54\times54$ lattice still differ. To check whether this is order, we vary the lattice size $L$ [Fig.~\ref{fig_frust_triangle}\CEF{(d)}]. Below $F_{1c}$ the difference $m_A-m_C$ decreases as $L$ grows for $F=0${, consistent with the absence of order of the triangular antiferromagnet at $F=0$~\cite{wannier,houtappel1950}}. Well above $F_{1c}$ it does not depend on $L$, as expected for long-range order. 

\begin{figure}[!htb]
    \centering
    \includegraphics[width=0.5\textwidth]{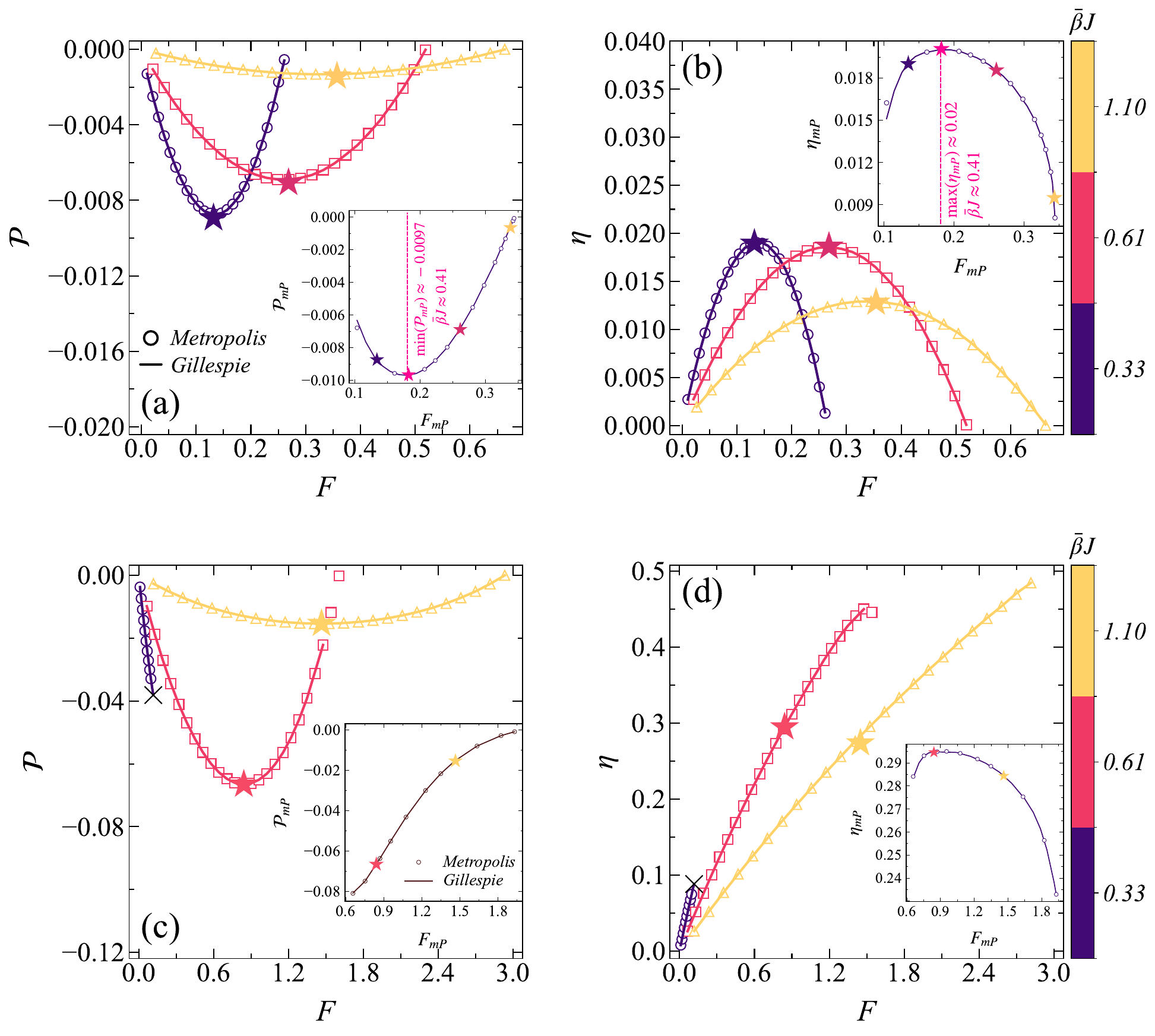}
\caption{ The depiction of power $\mathcal{P}$ [(a), (c)] and efficiency $\eta$ [(b), (d)] versus $F$, along the metastable branches $m_A=m_C<0<m_B$ and $m_\alpha<0$, for $\bar\beta J=0.33$, $0.61$ and $1.10$. Symbols: Metropolis dynamics  (via the exact mapping); lines: Gillespie dynamics. Stars mark the maximum power $\mathcal{P}_{mP}$. The engine regime {ranges} from $F=0$ to the stall force $F^*$, where $\mathcal{P}=0$ but $\langle\dot\sigma\rangle>0$~{ (ferrimagnetic)}. Insets: $\mathcal{P}_{mP}$ [(a), (c)] and $\eta_{mP}$ [(b), (d)] versus $F_{mP}$. 
$\mathcal{P}^*_{mP}\simeq-0.0097$ at $\bar\beta J\simeq0.41$ (ferrimagnetic) and $\mathcal{P}^*_{mP}\simeq-0.081$ at $\bar\beta J=0.5$ (ferromagnetic, {close to} the edge of the metastable branch). Parameters: $\beta_1=2,\beta_2=1$ and {$N=54\times54$}.  }
    \label{fig_engines_triangle}
\end{figure}

Lastly, we compare the occurrence of heat-engine regime
for the ferrimagnetic and ferromagnetic cases, as depicted
in Fig.~\ref{fig_engines_triangle}.

As in the mean-field description, in both
ferrimagnetic and ferromagnetic cases, the heat-engine
operations are possible when the system is constrained
in the metastable branch, the ferromagnetic
case presenting superior performances than the ferrimagnetic one. However,
unlike the all-to-all case, in which the metastable branch is a genuine steady state as $N\rightarrow\infty$, on the lattice
the system evolves toward the stable branch through nucleation, and the engine is a long-lived but quasi-stationary state.

Along the metastable branch,
in the ferromagnetic case, $\eta$ also approaches $\eta_C$ close to the stall force ($F^*\simeq4J$ for $\bar\beta J=1.10$), whereas for $\bar\beta J=0.33$ the system does not operate at maximum power because the branch decays (cross) before $\mathcal{P}$ reaches its minimum. Contrariwise, in the ferrimagnetic case the
system can operate at global maximum power, in which the largest power, $\mathcal{P}^*_{mP}\simeq-0.0097$, is close to the all-to-all value 
$\mathcal{P}^*_{mP}\simeq-0.010$. On the other hand,
its efficiencies remain small and $\eta_{mP}<\eta_{CA}<\eta_{C}$.

\section{Conclusions}

We studied phase transitions and thermodynamics of Ising models on a triangular lattice in simultaneous contact with two thermal reservoirs and subjected to a non-conservative {driving} for ferromagnetic, ferrimagnetic and frustrated interactions. The exact mapping of the nonequilibrium steady state into an effective equilibrium distribution allowed us to obtain all thermodynamic quantities as ensemble averages and to characterize the phase transitions precisely with equilibrium techniques, both for all-to-all interactions and on the lattice.
Although the three versions are described by similar equations of state, their thermodynamics is markedly different. The ferromagnetic case presents a single flux, reaching the Carnot efficiency at the stall force, where $\mathcal{P}$ and $\langle\dot\sigma\rangle$ vanish simultaneously, and $\eta^*_{mP}\simeq\eta_{CA}$ at the force $F^*_{mP}$ of maximum power. The ferrimagnetic case presents two fluxes, one of them purely dissipative, and its power and efficiency are about one order of magnitude smaller. In both cases, the engine operates only along the metastable branch, which on the lattice is a quasi-stationary regime. Conversely, the frustrated case exhibits no heat-engine regime, since at most one sublattice opposes the field and the remaining ones only dissipate. Hence, the topology of the sublattice interactions, rather than the existence of an ordered phase, determines the heat-engine operation.

As potential perspectives, it would be interesting to extend the present analysis to other frustrated geometries, such as the kagome lattice, and to sequential contact with the reservoirs, for which the exact mapping no longer holds.

\section{Acknowledgments}
CEF acknowledges the financial support from the Brazilian agencies CNPq (Grant No. 146224/2021-3) and FAPESP (Grants No. 2022/15453-0 and No. 2024/03763-0).
IVGC and FSF also acknowledge the financial support
from CNPq. F.S.F. was also supported by the Special Research Fund (BOF) of UHasselt (BOF23DOCBL14).

\bibliography{refs}

\appendix

\onecolumngrid

\setcounter{equation}{0}
\setcounter{figure}{0}
\setcounter{table}{0}
\setcounter{page}{1}
\setcounter{section}{0}
\makeatletter
\renewcommand{\theequation}{A\arabic{equation}}
\renewcommand{\thefigure}{A\arabic{figure}}
\renewcommand{\citenumfont}[1]{A#1}

\section{Ferrimagnetic and ferromagnetic cases on the triangular lattice}
\label{ap-lattice-ferri-ferro}

\begin{figure*}[ht]
    \centering
    \includegraphics[width=\textwidth]{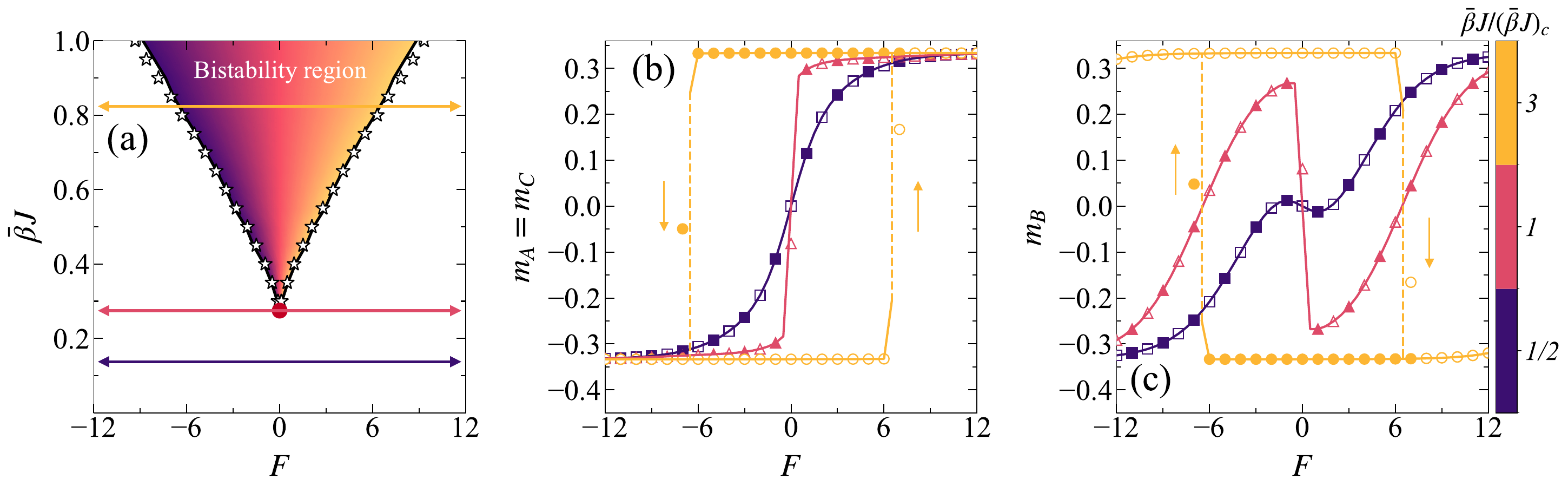}
 \caption{Ferrimagnetic case on the triangular lattice ($N=54\times54$) for $\beta_1=2$ and $\beta_2=1$. Lines: Gillespie dynamics; symbols: Metropolis dynamics by resorting to the exact mapping into equivalent equilibrium dynamics. (a) Phase diagram in the $(F,\bar\beta J)$ plane, where the lines and stars denote the spinodals obtained from forward and backward changes of $F$ by the amount $\Delta F=0.5$. The full circle marks the critical point $(\bar\beta J)_c=\ln3/4$, and the arrows indicate the cuts $\bar\beta J/(\bar\beta J)_c=1/2$, $1$ and $3$ shown in panels (b) and (c). (b) $m_A=m_C$ and (c) $m_B$ versus $F$, for forward (open symbols) and backward (filled symbols) changes of $F$. For $\bar\beta J/(\bar\beta J)_c=3$, dashed lines and arrows indicate the jumps between branches.}
    \label{fig_lattice_ferri_ferri}
\end{figure*}

\begin{figure}[ht]
    \centering
    \includegraphics[scale=0.45]{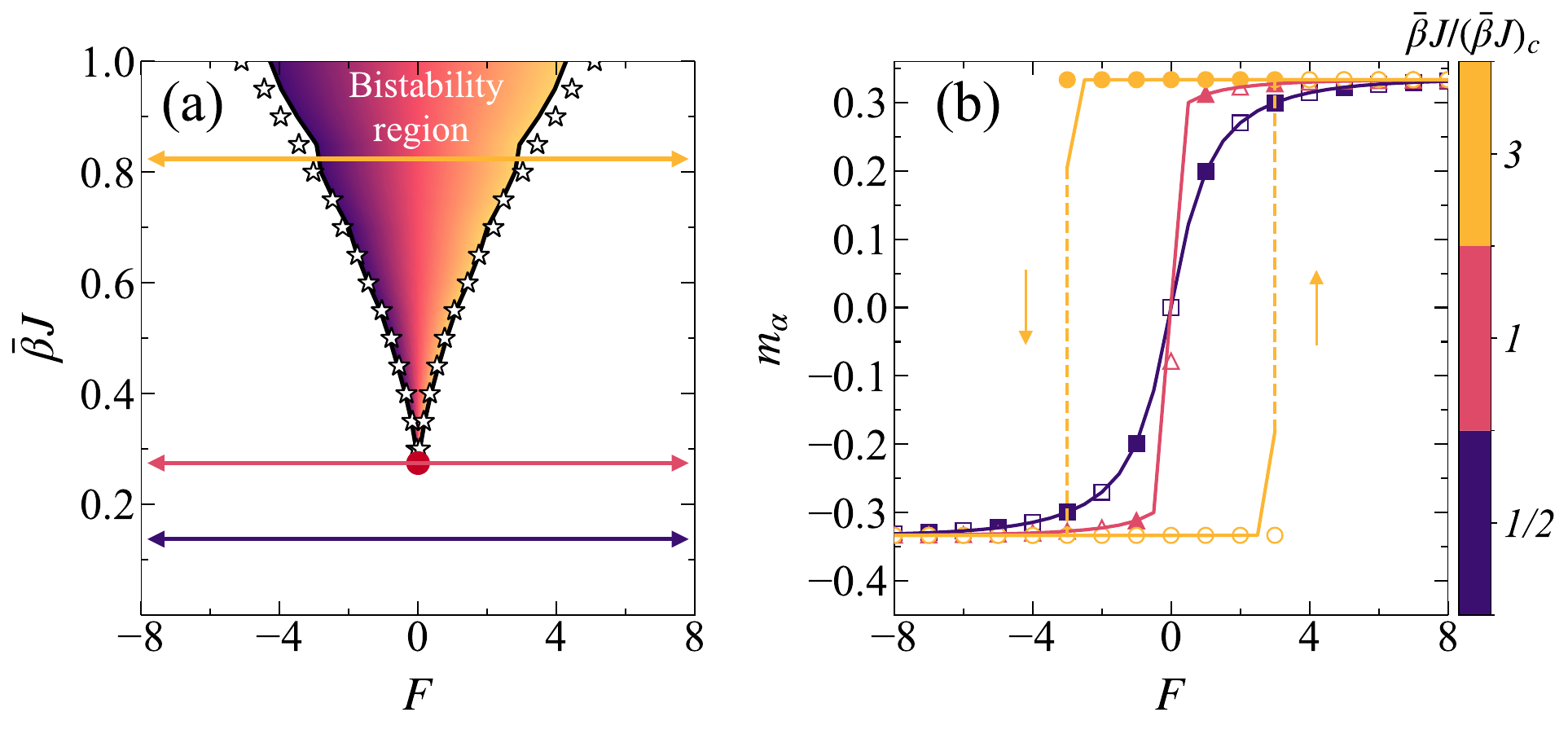}
  \caption{The same as before, but for the ferromagnetic case. 
  In (b), the depiction of $m_A=m_B=m_C$ versus $F$.}
    \label{fig_lattice_ferri_ferro}
\end{figure}

For {completeness}, we also show in Figs.~\ref{fig_lattice_ferri_ferri}
and \ref{fig_lattice_ferri_ferro} the phase diagrams and main features
of phases for ferrimagnetic and ferromagnetic interactions, respectively.

 The topology of phase diagrams are akin to the all-to-all ones: a paramagnetic phase for $\bar\beta J<(\bar\beta J)_c$ and, above the critical point $(\bar\beta J)_c=\ln3/4$, ordered phases with opposite orientations, $m_A=m_C\gtrless0\gtrless m_B$ (ferrimagnetic) and $m_\alpha\gtrless0$ (ferromagnetic), separated by a bistability region. {Below and at $(\bar\beta J)_c$ the magnetizations change smoothly with $F$, whereas above it they jump abruptly between branches near $F=0$.} However, it
 is worth mentioning that unlike the all-to-all case,  hysteretic branches depend on the simulational time and on the system size.

\end{document}